%% file: p.tex
\documentclass[dvipsnames]{article}

\usepackage{confer}

\usepackage{times}
\usepackage{latexsym}

\usepackage[T1]{fontenc}
\usepackage[utf8]{inputenc}
\usepackage{microtype}
\usepackage{inconsolata}
\usepackage{graphicx}

\usepackage[utf8]{inputenc} 
\usepackage[T1]{fontenc}    
\usepackage{hyperref}       
\usepackage{url}            
\usepackage{booktabs}       
\usepackage{amsfonts}       
\usepackage{nicefrac}       
\usepackage{microtype}      
\usepackage{xcolor}         

\usepackage{subfigure} 
\usepackage{multirow}
\usepackage{makecell}
\usepackage{algorithm}
\usepackage{algorithmic}
\usepackage{seqsplit}
\usepackage{minibox}
\usepackage{booktabs}       
\usepackage{amsfonts}       
\usepackage{nicefrac}       
\usepackage{amssymb}
\usepackage{enumitem} 
\usepackage{wrapfig}
\usepackage{listings}
\usepackage[normalem]{ulem}
\usepackage{adjustbox}
\usepackage{booktabs}
\usepackage{graphicx}
\usepackage{caption}
\usepackage[dvipsnames]{xcolor}

\usepackage{booktabs} 
\usepackage{tabularx} 
\usepackage{array}

\usepackage{tikz}
\usepackage{bm}
\usetikzlibrary{shapes,backgrounds,arrows,fit,calc,patterns}

\input{tools/cmds}
\input{tools/cmds_math}

\title{\texttt{LUA}: Functional Alignment of Large Code Models with Streaming Unit Tests}

\author{%
  Jaewoo Jeong \\
  CSE \\
  POSTECH\\
  \texttt{jaewoo.jeong@postech.ac.kr}
  \And
  Sangdon Park \\
  GSAI \& CSE \\
  POSTECH \\ 
  \texttt{sangdon@postech.ac.kr}
}

\begin{document}

\maketitle
\input{abstract}
\input{intro}
\input{rel}
\input{prob}
\input{method}
\input{exp}

\input{conc}
\clearpage
\input{ai}

\bibliographystyle{confer}
\bibliography{tml-lab,sml,llm}

\clearpage
\input{apdx}

\end{document}

%% file: tools/cmds.tex
\newcommand{\ie}{\emph{i.e.,}~}
\newcommand{\eg}{\emph{e.g.,}~}

\usepackage{pifont}
\newcommand{\cmark}{{\color{ForestGreen}\ding{51}}} 
\newcommand{\xmark}{{\color{red}\ding{55}}} 

\newcommand{\para}[1]{\textbf{#1}}

%% file: tools/cmds_math.tex
\usepackage{amsmath} 
\usepackage{bm} 
\usepackage{bbm} 
\usepackage{amsthm}
\usepackage{mathtools}

\newcommand{\ep}{\varepsilon}
\renewcommand{\epsilon}{\ep}

\makeatletter
\@ifundefined{proposition}{%
    
}{}
\@ifundefined{definition}{%
}{}
\@ifundefined{lemma}{%
    
}{}
\@ifundefined{corollary}{%
    \newtheorem{corollary}{Corollary}
}{}
\@ifundefined{theorem}{%
    
}{}
\@ifundefined{corollary}{%
    
}{}
\@ifundefined{assumption}{%
    
}{}
\@ifundefined{problem}{%
    
}{}
\@ifundefined{problem*}{%
    \newtheorem*{problem*}{Problem}
}{}
\@ifundefined{claim}{%
    
}{}
\@ifundefined{example}{%
    
}{}
\@ifundefined{implication}{%
    
}{}
\@ifundefined{remark*}{%
    \newtheorem*{remark*}{Remark}
}{}
\makeatother

\newtheorem{innercustomgeneric}{\customgenericname}
\providecommand{\customgenericname}{}
\newcommand{\newcustomtheorem}[2]{%
  \newenvironment{#1}[1]
  {%
   \renewcommand\customgenericname{#2}%
   \renewcommand\theinnercustomgeneric{##1}%
   \innercustomgeneric
  }
  {\endinnercustomgeneric}
}
\newcustomtheorem{customclaim}{Claim}

\renewcommand{\[}						{\left[}

\providecommand{\Exp}{\mathbbm{E}}

\def\w{\mathbf{w}}
\def\x{\mathbf{x}}
\def\y{\mathbf{y}}

\def\W{\mathbf{W}}

\def\As{\mathcal{{A}}}

\def\Ss{\mathcal{{S}}}

\def\Us{\mathcal{{U}}}

\def\Ws{\mathcal{{W}}}

%% file: abstract.tex
\begin{abstract}
Large code models (LCMs) have shown strong performance in solving practical software engineering tasks. 
However, the generated code may not fully align with the user's specification, motivating further alignment steps through reinforcement learning (RL) based finetuning. 
Recent RL-based finetuning methods for LCMs exploit code-specific properties, particularly the executable property, by using feedback from unit test executions. 
Yet, existing methods use a limited set of unit tests. 
In this paper, we investigate how to effectively leverage a large number of unit tests by rethinking curriculum learning as a unit test selection problem.
Whilst prior work has applied curriculum learning to order training problems by difficulty, we utilize it to identify informative unit tests from a \emph{large continuously generated pool}. 
To this end, we propose a lightweight test-difficulty learning layer that estimates the informativeness of individual unit tests, together with an adaptive decoding strategy that selects the tests according to the learned informativeness scores.
In particular, 
we study the scaling behavior of unit-test feedback, the efficiency of test selection, and the need for adaptive selection as the informativeness changes during training. 
We find that simply executing more tests increases computation cost without necessarily improving performance.
In contrast, our adaptive selector effectively tracks informative tests from a \emph{continuously generated pool}, achieving better downstream performance at a lower computational cost.
Experiments across diverse LCMs and multiple benchmarks demonstrate that our method effectively leverages a large number of unit tests and consistently improves coding performance over standard reinforcement learning based finetuning. 
\end{abstract}

%% file: intro.tex
\section{Introduction}

Large language models (LLMs) have demonstrated strong performance in a variety of tasks, including question answering, code generation, and software engineering tasks \citep{grattafiori2024llama3herdmodels, deepseekai2025deepseekr1incentivizingreasoningcapability}.
Large code models (LCMs), specialized LLMs for code-related tasks, address core challenges in software development, including code summarization \citep{Ahmed2024Summarization, sun2025summarization}, code generation \citep{li2024evocodebench, light2025sfs, miserendino2025swelancer}, algorithmic problem-solving \citep{chen2023codet, chen2024divideandconquer, openai2025competitiveprogramminglargereasoning}, and security patch generation \citep{harer2018repair, hu2025sok, kim:atlantis}.

Despite recent performance improvements in LCMs, a discrepancy remains between human expectations and the actual capabilities of the generated code \citep{tian2025codehalu, agarwal2025codemiragehallucinationscodegenerated}.
Such discrepancies, often referred to as \emph{hallucination in LCMs}, have been documented across various benchmarks designed to capture such phenomena \citep{chen2021codex, du2024mercury, zhu2025cvebench}.
The \emph{hallucination} problem can be alleviated by different methods based on pre-training \citep{kalai2025languagemodelshallucinate}, post-training \citep{wei2024selfcodealign, gehring2025rlef}, or hallucination control \citep{jeong2025selectivecodegenerationfunctional}. 
In particular, 
reinforcement learning (RL) based finetuning methods for mitigating the hallucination problem have received considerable attention for their efficacy \citep{deepseekai2025deepseekr1incentivizingreasoningcapability, openai2025competitiveprogramminglargereasoning}, although they often incur high computational costs.

In natural language, defining a reliable reward is a non-trivial task. 
For example, 
\citet{ouyang2022training} collect pairwise preference data, 
whereas 
\citet{roit2023factually} leverage a textual entailment \citep{bowman2015large} as a proxy for correctness and validity. 
Such approaches therefore often require additional effort in data collection or annotation to construct a reliable reward signal.
In contrast, 
programming languages offer a distinct advantage 
by leveraging the \emph{executable property} enabled by formally defined syntax and semantics. 
When code is evaluated on specific inputs, \ie unit tests, its execution behavior provides a simple and automated measure of functionality, 
which can be directly used for RL-based finetuning \citep{kimiteam2025kimik15scalingreinforcement, jain2025multiturn}.

However, the practical applicability of RL-based finetuning of LCMs is hindered by two fundamental limitations: 
(1) the limited availability of unit tests and (2) the absence of a reliable selection mechanism.
In particular, 
existing datasets typically provide only a limited number of fixed unit tests \citep{hendrycks2021apps}, restricting the ability of RL-based finetuning to leverage fine-grained execution-based reward signals. 
To address this limitation, recent approaches leverage automated test generation techniques, such as fuzzing~\citep{liu2023evalplus, openai2025competitiveprogramminglargereasoning, kimiteam2025kimik15scalingreinforcement} to augment unit tests for each problem. 

Addressing the scarcity of unit tests in this way introduces a new challenge, as the resulting test pools can be computationally expensive to execute during training and may dilute the useful learning signals.
This necessitates a reliable mechanism for selecting informative unit tests from a dynamically growing pool. 
While recent work has explored efficient finetuning strategies for general-purpose LLMs \citep{yu2025dapoopensourcellmreinforcement, shi2025efficientreinforcementfinetuningadaptive, sun2025improving},
these methods do not explicitly consider unit tests, and are not designed to adapt to dynamic environments in which unit tests are continuously generated. 

In this paper, to bridge this gap, we propose an adaptive unit test based training framework designed for functional alignment of LCMs. 
In particular, we \emph{repurpose} curriculum learning~\citep{bengio2009curriculum} as a mechanism for prioritizing large pools of unit tests according to their empirical difficulty. 
In RL-based finetuning, samples that are neither too easy nor too hard provide the most informative learning signal \citep{sun2025improving, yu2025dapoopensourcellmreinforcement}.
Motivated by this observation, we claim that \emph{uncertain} unit tests, those that the  generated code may or may not pass, are the most effective for functional alignment.   
To selectively leverage such tests from a continuously augmented pool, 
we introduce a test-selection policy for their selection with an adaptive unit test decoding strategy that dynamically identifies informative candidates. 
Furthermore, 
we formulate the code generation learning task and unit test decoding task within a unified RL framework, dubbed \texttt{L}arge-Scale \texttt{U}nit Test \texttt{A}ligner (\texttt{LUA}).
We demonstrate the efficacy of \texttt{LUA} across multiple models and experimental settings, outperforming existing baselines.
To ensure reproducibility, all code, datasets, and checkpoints will be released upon publication.

\begin{figure*}[t]
\centering
\includegraphics[width=0.9\linewidth]{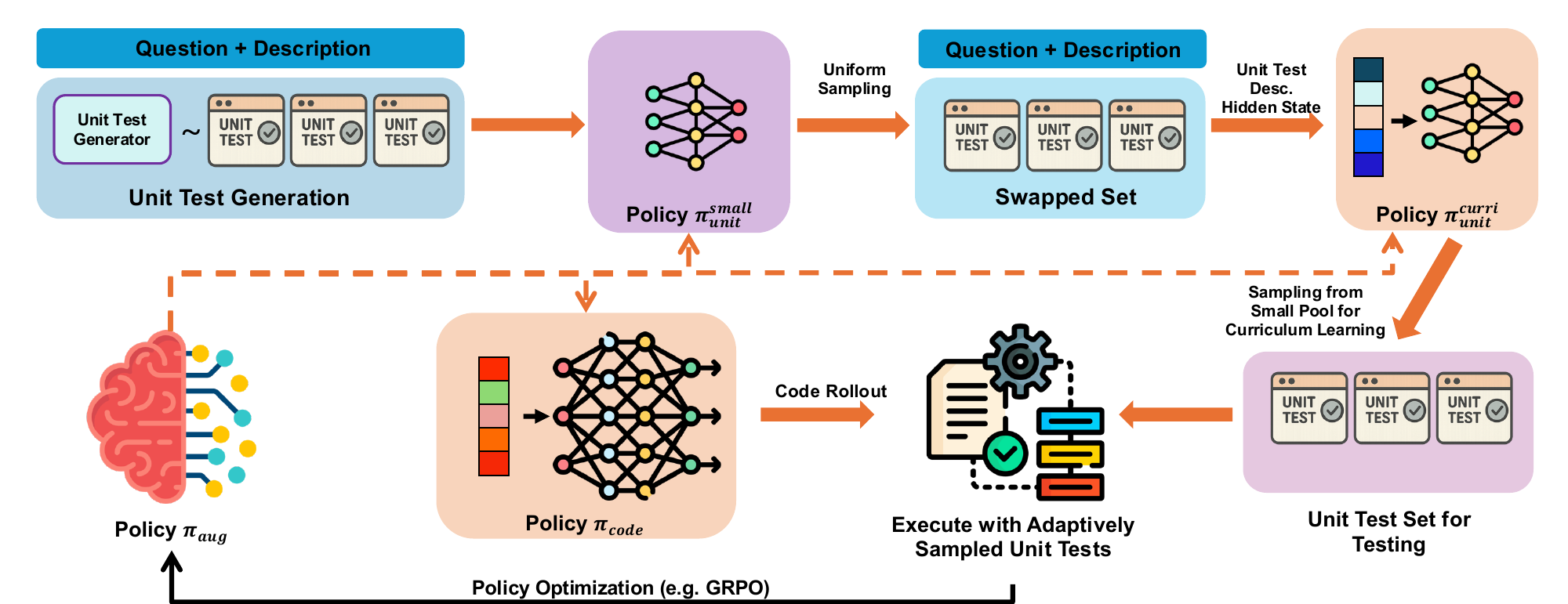}
\caption{
Overview of our proposed policy with decoding and reinforcement learning process. 
Our method optimizes an augmented policy $\pi_\text{aug}$ which integrates $\pi_\text{code}$, $\pi_\text{unit}^\text{small}$, and $\pi_\text{unit}^\text{curri}$. 
Given a prompt and a dynamically expanding pool of unit tests, $\pi_\text{unit}^\text{small}$ first samples a small subset from the pool.
Then, $\pi_\text{unit}^\text{curri}$ selects the uncertain unit tests to provide informative learning signals. 
Finally, $\pi_\text{code}$ generates code candidates through rollouts during the reinforcement learning process.
}
\label{fig:main}
\end{figure*}

%% file: rel.tex
\section{Related Work}\label{sec:rel}

We review prior work on execution-based LCM finetuning, methods that leverage unit tests, and curriculum learning.

\para{Execution Based Finetuning.}
The \emph{executable property} of code enables direct observation of program behavior, which can serve as a proxy for correctness.
Several works~\citep{le2022coderl, shojaee2023executionbased, liu2023rltf} leverage execution signals in RL-based finetuning. 
Proximal policy optimization (PPO) \citep{schulman2017proximalpolicyoptimizationalgorithms}, a policy optimization based on trust region policy optimization \citep{trpo15schulman}, has been widely adopted~\citep{shojaee2023executionbased, jiang2024ledex, dou2024stepcoderimprovecodegeneration}, with execution feedback incorporated as a reward signal.  
Extending this work, \citet{gehring2025rlef} apply PPO in a multi-turn setting, while \citep{deepseekai2025deepseekr1incentivizingreasoningcapability, kimiteam2025kimik15scalingreinforcement, openai2025competitiveprogramminglargereasoning} exploit such signals in large-scale models to achieve substantial performance gains.
Our method similarly uses execution feedback to finetune LCMs, but addresses the complementary problem of selecting informative unit tests from a large candidate pool.

\para{Unit Tests Leveraged in Finetuning.}
Finetuning LCMs with execution feedback relies on program execution with specific input test cases. 
Consequently, using the appropriate input is crucial for obtaining informative execution feedback. 
Motivated by this, \citet{le2022coderl, shojaee2023executionbased, dou2024stepcoderimprovecodegeneration} augment unit tests from the APPS dataset \citep{hendrycks2021apps}. 
\citet{gehring2025rlef} use the CodeContests dataset provided by \citet{li2022alphacode}, which employs a mutation strategy to create test cases. 
\citet{openai2025competitiveprogramminglargereasoning} leverages model-generated unit tests during inference but does not disclose how unit tests are used during finetuning, while \citet{kimiteam2025kimik15scalingreinforcement} uses an open-source library to generate a pool of unit tests before finetuning. 
Methods such as \citep{wang2025coevolving, lee2026learning} generates unit tests for finetuning using LLMs.
Existing methods generally rely on a \emph{fixed} unit-test dataset constructed prior to the finetuning stage. 
In contrast, our method leverages a dynamically expanding pool of generated unit tests and adaptively selects informative tests. 

\para{Curriculum Learning.}
Curriculum learning \citep{bengio2009curriculum} has been applied to improve general LLM finetuning efficiency by controlling the difficulty of training examples. 
However, existing approaches primarily operate at the problem level and are not designed to adapt the curriculum at the unit-test level. 
\citet{shi2025efficientreinforcementfinetuningadaptive} rely on predefined difficulty annotations, while \citet{sun2025improving} employ a difficulty-prediction attention-based framework tailored to natural-language and mathematical domains. 
In the context of LCMs,  
\citet{Han2026Encur, he2025clcosum, nair2024curriculum} estimate task difficulty from programming language syntax, 
while other methods 
\citep{kimiteam2025kimik15scalingreinforcement, shi2025efficientreinforcementfinetuningadaptive} rely on datasets with fixed unit-test sets and problem-level difficulty labels.
In contrast, our approach learns a unit test curriculum without requiring additional difficulty annotations. 

%% file: prob.tex
\section{Problem} \label{sec:problem}

We formulate our framework as a token generation problem within a dynamic environment guided by continuously generated unit tests. 
We present the problem setup in \ref{subsec:problem_setup} and the learning formulation in \ref{subsec:problem_formulation}.

\subsection{Problem Setup} \label{subsec:problem_setup}
We consider a practical setting, in which the unit test generator incrementally expands the test suite by generating new unit tests throughout training. 
This setup is inspired by prior work that generates additional tests on demand \citep{openai2025competitiveprogramminglargereasoning, kimiteam2025kimik15scalingreinforcement, li2022alphacode}.
It allows us to evaluate our method when the available test suite continuously evolves throughout training. 

\subsection{Problem Formulation} \label{subsec:problem_formulation}

We view the learning problem as a Markov Decision Process (MDP), defined by the tuple ($\Ss, \As, P, R, p$), where $\Ss$ represents the state space, $\As$ the action space, $P$ the transition kernel, $R$ the reward function, and $p$ the initial state distribution. 

\para{Action.} The action space $\As$ consists of standard tokens $\Ws$ and unit test index tokens $\Us$.
Each unit test index $i \in \Us$ is mapped to a specific unit test via $\texttt{test-fetch}$; \ie $\texttt{test-fetch}(i) = (u, v)$ denotes the unit test with index $i$, described by an input $u$ and an output $v$. 
We further denote $\As^*$ as the set of all finite sequences of actions in $\As$.

\para{State.} The state space $\Ss$ represents the sequence of selected actions, defined by $\Ss \coloneqq (\Ws \cup \Us)^{*}\subseteq \As^*$. 
We define the initial state $s_0 \in \Ss$ as a prompt consisting of a problem and unit test descriptions. 
In particular, given a coding problem $\x_\text{prob}$ and $U$ unit test descriptions for $\x_\text{prob}$, the initial state is formulated as $s_0 \coloneqq (\x_\text{prob}, \x_\text{unit}^{(1)}, \dots, \x_\text{unit}^{(U)})$, where $\x_\text{unit}^{(k)}$ denotes the $k$-th unit test description.

\para{Transition.}
The transition kernel $P: \Ss \times \As \rightarrow \Ss$ is defined as a deterministic function $P(s, a) \coloneqq [s, a]$, where $[s,a]$ denotes the concatenation of the current state $s$ and the selected action $a$. 

\para{Policy.}
Building on these notations, we consider a policy $\pi: \Ss \to \Delta(\As)$, 
where $\Delta(\As)$ denotes the set of probability distributions over the action space $\As$. Given the action distribution $\pi(s_t)$, a decoding strategy $d: \Delta(\As) \to \As$ selects the next action as $a_t = d(\pi(s_t))$. We provide the full details of our policy in Section~\ref{sec:policy_design}

\para{Reward.}
To evaluate the actions generated by the policy, we define a reward function $R(s_h, a_h)$ that primarily measures the functional correctness of the generated output against fetched unit tests. 
We provide the details of the reward function in \ref{sec:reward_design}.

\para{Goal.} The learning objective is to find an optimal policy $\pi^{*}$ that maximizes the expected reward. 
Formally, we define $\pi^* \in \arg\max_{\pi} \Exp\left[R(s_{H_\text{term}}, a_{H_\text{term}})\right]$, where $H_\text{term} \le H$ denotes the terminal step and $H$ is the maximum horizon. 
An episode terminates either when the maximum horizon $H$ is reached or an \texttt{EOS} token is generated.
The expectation is taken over the initial-state distribution $p$ and the sequence of generated actions.
While we consider sparse rewards provided at episode termination, this formulation naturally extends to dense reward settings.

%% file: method.tex
\section{Aligning LCMs with Large-Scale Unit Tests}
\label{sec:method}

We propose an RL-based framework for functional alignment of LCMs that leverages a large-scale pool of unit tests as fine-grained execution feedback. 
However, exhaustively evaluating a large test pool is computationally expensive and may even degrade performance.
To address this bottleneck, we draw inspiration from curriculum learning, and select ``uncertain'' unit tests to improve learning efficiency. 

Figure~\ref{fig:main} provides an overview of our framework.
We first present our motivation experiments in \ref{sec:motivation_exp}, demonstrating the need for our method. 
\ref{sec:policy_design} then formulates the hierarchical policy design,
Section \ref{sec:reward_design} defines the reward function, 
and \ref{sec:adaptive_decoding} details our decoding strategy for curriculum learning.
Finally, Section~\ref{sec:training_obj_alg} and Appendix~\ref{apdx:policy_impl} present our meta-reinforcement learning algorithm, designed to be compatible with any policy optimization method.

\subsection{Motivation: More Unit Tests Are Not Always Better}\label{sec:motivation_exp}

\begin{table}[ht]
\caption{
Motivation experiment results on Qwen3-4B with varying number of unit tests used for reward calculation. All results are reported at  training step 60. 
}
\centering
\label{tab:motivation_num_tests}
\begin{tabular}{lcccccc}
\toprule
\multirow{2}{*}{\textbf{\# Tests ($K$)}}
& \multicolumn{2}{c}{\textbf{LCB v5}}
& \multicolumn{2}{c}{\textbf{CodeForces}}
& \textbf{HumanEval+}
& \multirow{2}{*}{\textbf{Average.}} \\
\cmidrule(lr){2-3}
\cmidrule(lr){4-5}
\cmidrule(lr){6-6}
&
\textbf{pass@1}
& \textbf{pass@8}
& \textbf{pass@1}
& \textbf{pass@8}
& \textbf{pass@1}
& \\
\midrule
1 
& 26.5 & 34.9
& 14.6 & 27.2
& 78.4
& \textbf{36.32} \\

8 
& 26.0 & 33.8
& 13.2 & 26.6
& 77.8
& 35.48 \\

16 
& 26.5 & 35.3
& 12.6 & 26.4
& 78.0
& 35.76 \\

Full 
& 25.9 & 33.5
& 12.2 & 23.9
& 77.3
& 34.56 \\
\bottomrule
\end{tabular}
\end{table}

We first examine whether using more unit tests for reward computation improves downstream performance.
Here, we follow the experimental setup described in Section~\ref{sec:exp}, varying the number of unit tests used to compute the reward defined in (\ref{eq:prior_reward}). 
In particular, using more unit tests for reward computation can provide broader feedback during RL finetuning. 
However, our results show that increasing the number of unit tests does not consistently improve downstream performance at the same step. 
As shown in Table~\ref{tab:motivation_num_tests}, using a single unit test for reward calculation achieves the best average performance of $36.32$, while using the full test suite achieves $34.56$. 

These results indicate that simply scaling the amount of unit-test feedback is insufficient for RL finetuning;
this raises the question of \emph{which unit tests to execute for the current policy,} rather than simply scaling the number of tests.
We therefore explore whether adapting test selection to the policy as it evolves during post-training can provide effective signals. 
This motivates our method, which learns to prioritize informative unit tests from a dynamic unit test pool without executing all tests.

\subsection{Augmented Policy Design}\label{sec:policy_design}

\para{Overview. } We formally define our augmented policy $\pi_\text{aug}$, which jointly models unit-test selection and code generation. 
The augmented policy operates through a three-phase process: 
(1) candidate test sampling from the generated pool $S_t$ to a small unit test pool by a policy $\pi_\text{unit}^{\text{small}}$ (\eg this policy loads unit tests from slow storage to memory),
(2) curriculum test sampling from a small unit test pool for curriculum learning by a policy $\pi_\text{unit}^\text{curri}$ (\eg selecting uncertain unit tests for curriculum learning),
and 
(3) code generation using a policy $\pi_\text{code}$.

Formally, we factorize the augmented policy into three components as follows: 
\begin{equation*}
    \pi_\text{aug}(
        \hat{\y}, \mathcal{U}_\text{curri}, \mathcal{U}_\text{small}
        \mid s_0
    )
    \coloneqq
    \pi_\text{unit}^\text{small}(
        \mathcal{U}_\text{small}
        \mid \mathbf{x}_\text{prob}
    )
    \cdot
    \pi_\text{unit}^\text{curri}(
        \mathcal{U}_\text{curri}
        \mid s_0, \mathcal{U}_\text{small}
    ) 
    \cdot
    \pi_\text{code}(
        \hat{\y}
        \mid \mathbf{x}_\text{prob},
        \mathcal{U}_\text{curri}
    )
\end{equation*}
where $s_0$ denotes the initial problem context associated with $\x_\text{prob}$, 
$\Us_\text{small}$ is the tractable candidate pool of unit tests filtered from $\Us$, 
$\Us_\text{curri} \subseteq \Us_\text{small}$ is the specific unit test set selected for curriculum learning, 
and 
$\hat{\y}$ denotes the final sequence of generated code tokens.

We further define action spaces, $\As_\text{unit} \coloneqq \Us$ and $\As_\text{code} \coloneqq \Ws$, corresponding to unit-test index tokens and code tokens, respectively. 
For a subset $\Ss \subseteq \As$, we denote by $\Delta_\mathcal{S}(\mathcal{A})$ the simplex over $\mathcal{A}$ whose support is restricted to $\mathcal{S}$.

\para{Phase 1: $\pi_\text{unit}^\text{small}$.} The primary role of the filtering policy $\pi_\text{unit}^\text{small}: \Ss \rightarrow \Delta_{\As_\text{unit}^{*}}(\As)$ is to reduce an intractable unit test pool to a candidate pool $\Us_\text{small}$.
At any given training step $t$, the full unit test pool may be too large to enumerate, making it impractical to sample from an arbitrary distribution over the entire space.
Moreover, we assume that no prior information is available about the informativeness of individual unit tests.
Under these constraints, 
$\pi_\text{unit}^\text{small}$ uniformly samples a tractable subset. 

\para{Phase 2: $\pi_\text{unit}^\text{curri}$ and $\tilde{\pi}_\text{unit}^\text{curri}$.} The curriculum policy $\pi_\text{unit}^\text{curri}: \Ss \rightarrow \Delta_{\As_\text{unit}^{*}}(\As)$ selects the uncertain unit tests from the reduced pool $\Us_\text{small}$.
We parameterize this selection process using a token-level unit-test policy $\tilde{\pi}_\text{unit}^\text{curri}: \Ss \rightarrow \Delta_{\As_\text{unit}}(\As)$.
\textcolor{red}{
}

For each candidate unit test, we pair the problem description with the $i$-th unit test description
$s_\text{unit}^{(i)} \coloneqq (\x_\text{prob}, \x_\text{unit}^{(i)})$.
We forward $s_\text{unit}^{(i)}$ through the original model and denote the last-token hidden representation by $\phi(s_\text{unit}^{(i)}) \in \mathbb{R}^{D}$, where $\phi: \Ss \rightarrow \mathbb{R}^{D}$.
Using a learnable scoring vector $\w_\text{unit} \in \mathbb{R}^{D}$, we assign each candidate unit test a score $z_i \coloneqq \w_\text{unit}^{\top}\phi(s_\text{unit}^{(i)})$.
Applying a softmax $\sigma$ over all candidates in $\Us_\text{small}$ yields
a per-test selection distribution:
\begin{equation*}
\tilde{\pi}_\text{unit}^\text{curri}
(a=i \mid s_0, \Us_\text{small})
\coloneqq
\left[
\sigma\!\left(
\left\{
\w_\text{unit}^{\top}
\phi(s_\text{unit}^{(j)})
\right\}_{j=1}^{|\Us_\text{small}|}
\right)
\right]_i
\end{equation*}
where the action $a$ corresponds to selecting the $i-th$ unit test in $\Us_\text{small}$. 

The subset-level curriculum policy $\pi_\text{unit}^\text{curri}$ is then obtained by drawing a curriculum subset from the per-test distribution $\tilde{\pi}_\text{unit}^\text{curri}$. 
In particular, 
\begin{equation*}
    \Us_\text{curri}
    \sim
    \pi_\text{unit}^\text{curri}(\cdot \mid s_0, \Us_\text{small})
\end{equation*}
is formed by sampling individual unit tests according to $\tilde{\pi}_\text{unit}^\text{curri}(\cdot\mid s_0, \Us_\text{small})$. 
 
\para{Phase 3: $\pi_\text{code}$ and $\tilde{\pi}_\text{code}$.} The coding policy $\pi_\text{code}: \Ss \rightarrow \Delta(\As_\text{code}^{*})$ generates the final code tokens $\hat{\y}$ conditioned on the problem $\x_\text{prob}$. 
We parameterize it through a token-level policy $\tilde{\pi}_\text{code}: \Ss \rightarrow \Delta(\As_\text{code})$ with a learnable matrix $\mathbf{W}_\text{code} \in \mathbb{R}^{|\As_\text{code}| \times D}$.
At each decoding step $h$, the state
$s_h \coloneqq (\x_\text{prob}, \Us_\text{curri}, \hat{\y}_{<h})$ collects
the input context and the tokens generated so far, and the next token distribution is given by
\begin{equation*}
    \tilde{\pi}_\text{code}(a_h \mid s_h)
    \coloneqq \sigma\!\left( \W_\text{code} \cdot \phi(s_h) \right).
\end{equation*}
The sequence-level policy $\pi_\text{code}$ is then induced autoregressively. 

Although the initial state contains both the problem and unit test descriptions, \ie $(\x_\text{prob}, \x_\text{unit}^{(1)}, \dots, \x_\text{unit}^{(U)})$, each policy conditions on only a relevant subset:
the coding policy attends to $\x_\text{prob}$ alone, while the unit test policy attends to $\x_\text{prob}$ paired with a specific unit test.

\subsection{Reward Function Design}\label{sec:reward_design}

Our framework dynamically constructs the unit test set for reward evaluation. 
We explain how this dynamic test set is incorporated into the reward function.

\para{Prior Reward Function. }
The conventional reward function \citep{le2022coderl, gehring2025rlef} implicitly evaluates the generated code against a fixed unit test set. 
We make this dependence explicit by introducing $\Us_\text{fixed}$ into the  formulation: 
\begin{equation}
\label{eq:prior_reward}
\begin{aligned}
&R(s_t, a_t; \mathcal{U}_\text{fixed}) \coloneqq 
\begin{cases}
\displaystyle
\frac{1}{|\mathcal{U}_\text{fixed}|} 
\sum_{(u,v) \in \mathcal{U}_\text{fixed}}
\mathbbm{1}[\hat{\mathbf{y}}(u) = v]
& \text{if } a_t = \texttt{EOS}, \\[0.4ex]
0 & \text{otherwise}.
\end{cases}
\end{aligned}
\end{equation}

\para{Our framework. }In contrast, we replace the fixed unit test set $\Us_\text{fixed}$ with a fully dynamic subset $\Us_\text{curri}$, which changes throughout RL training.
At training step $t$, the reward is defined as:
\begin{equation}
R(s_t,a_t;\Us_\text{curri}) \coloneqq
\begin{cases}
\displaystyle
\mathop{\hat\Exp}_{(u,v)\sim\Us_\text{curri}}
\!\bigl[\mathbbm{1}[{\hat{\y}}(u)\!=\!v]\bigr] &\text{if } a_t=\texttt{EOS} \\[0.4ex]
0 &\text{otherwise}
\end{cases},
\end{equation}
where $(u, v)$ is the unit test. 
Crucially, the test cases $\Us_\text{curri}$ are not fixed but sampled from the curriculum policy $\pi_\text{unit}^\text{curri}$.

\subsection{Adaptive Unit Test Decoding}\label{sec:adaptive_decoding}

Under the standard reinforcement learning objective of maximizing the expected return, $\tilde{\pi}^{\text{curri}}_{\text{unit}}$ would tend toward selecting easier unit tests, with higher rewards. 
Rather than sampling from $\tilde{\pi}^{\text{curri}}_{\text{unit}}$ directly, we define
$\pi^{\text{ada}}$ through \emph{adaptive unit test decoding}, which
centers the selection on the median of $\tilde{\pi}^{\text{curri}}_{\text{unit}}$ and
down-weights candidates with extreme scores.

Tests with intermediate scores lie near the current capability boundary, where the model exhibits less consistent outcomes. 
To formalize the sampling process, we define the median score as follows:
\begin{equation*}
    u_\text{med} = \textsc{Median}(\{ \tilde{\pi}_\text{unit}^\text{curri} (u \mid s_h) \mid u \in \Us_\text{small} \}),
\end{equation*}
We transform the original distribution into an adaptive distribution $\pi_\text{ada}$ by applying a Gaussian-weighting at the median score. 
\begin{equation*}
\begin{aligned}
\pi_\text{ada}(u \mid s_h)
&\propto
\exp\!\left(
    -\frac{
        \left(\tilde{\pi}_\text{unit}^\text{curri}(u \mid s_h)
        - u_{\text{med}}\right)^2}{\sigma}
\right),
\end{aligned}
\end{equation*}
where $\sigma > 0$ controls the width of the weighting kernel.

Finally, we sample a unit test index from $\pi_\text{ada}(\cdot \mid s_h)$, called \emph{adaptive unit test decoding} $d_\text{unit}$. 
This decoding strategy is \emph{inherently adaptive}: as the policy learning proceeds, the previously difficult tests become easy, causing their scores to move away from the median as the policy improves. 
This strategy continuously shifts towards the unit tests that remain near the current capability boundary. 

In short, our final decoding strategy is defined as follows:
\begin{equation*}
d_\text{aug}(\delta) \coloneqq 
\begin{cases} 
    d_\text{unit} (\delta) & \text{if } \delta \in \Delta_{\As_\text{unit}}(\As) \\
    d_\text{code} (\delta) & \text{otherwise} 
\end{cases}.
\end{equation*}
Here, 
$\delta$ denotes a distribution over actions
and
$d_\text{code}$ is a standard decoding method for code.

\begin{algorithm}[h]
\caption{\texttt{L}arge-Scale \texttt{U}nit Test \texttt{A}ligner (\texttt{LUA})}
\label{alg:ours}
\begin{algorithmic}[1]
    \STATE \textbf{Input:} Initial augmented policy $\pi_\text{aug}$, Dataset $\mathcal{D}$, Total epochs $E$, Filter update interval $I_\text{small}$, $\sigma$
    \FOR{$e = 1, \dots, E$} 
        \STATE {\color{gray}\texttt{// Phase 1: Periodic Tractable Pool Filtering}}
        \IF{$e \pmod{I_\text{small}} == 0$}
            \FOR{each $d \in \mathcal{D}$}
                \STATE Sample $\mathcal{U}_\text{small} \sim \pi_\text{unit}^\text{small}(\cdot \mid d)$ under uniform dist.
            \ENDFOR
        \ENDIF

        \FOR{context $s_0 \gets (\mathbf{x}_\text{prob}, \mathbf{x}_\text{unit}^{(1)}, \dots) \in \mathcal{D}$}
            \STATE {\color{gray}\texttt{// Phase 2: Curriculum Selection}}
            \STATE Sample $\Us_\text{curri} \sim \pi_\text{ada} (\cdot \mid s_0, \Us_\text{small})$ 
            
            \STATE {\color{gray}\texttt{// Phase 3: Conditional Code Generation Rollout}}
            \FOR{$h=1, \dots, H$}
                \STATE Sample code token $a_h \sim \pi_\text{code}(\cdot \mid s_h)$ 
                \STATE Reward $r_h \gets R(s_h, a_h; \Us_\text{curri})$ \hfill{Non-zero only if $a_h = \texttt{EOS}$}
                \STATE Update state $s_{h+1} \gets [s_h, a_h]$
            \ENDFOR
            
            \STATE $\pi_\text{aug} \gets \textsc{PolicyUpdate}(\pi_\text{aug}, r_1, \dots, r_H)$ \label{alg:line:po} \hfill{Policy optimization algorithm}
        \ENDFOR
    \ENDFOR
    \RETURN $\pi_\text{aug}$
\end{algorithmic}
\end{algorithm}

\subsection{Joint Objective for Code Generation and Curriculum Test Selection\label{sec:training_obj_alg}}

\para{Training Objective. } The augmented policy is trained to maximize the expected reward. 
Unlike conventional execution-based finetuning, where the reward is computed from a fixed set of unit tests, our objective depends on a dynamically selected subset of unit tests. 

\para{Algorithm. }We propose a meta-reinforcement learning algorithm (Algorithm \ref{alg:ours}) to learn our policy $\pi_\text{aug}$ over large-scale unit tests, dubbed \texttt{L}arge-Scale \texttt{U}nit Test \texttt{A}ligner (\texttt{LUA}).
In particular, 
our algorithm follows the standard reinforcement learning pipeline along with a few modifications to unit test sampling. 
The training process employs a standard policy update, denoted as \textsc{PolicyUpdate} in Line \ref{alg:line:po}, which can be instantiated from a standard RL algorithm such as GRPO and PPO.

%% file: exp.tex
\section{Experiments}\label{sec:exp}

We empirically evaluate LUA with a learned test-selection policy and an adaptive decoding strategy, across diverse benchmark datasets. We first examine whether simply scaling the number of unit tests improves downstream performance, and then investigate whether informative test selection can achieve stronger performance with fewer test executions. Finally, we analyze why test selection needs to adapt throughout training and how the learned selector behaves as the policy evolves.

\subsection{Experimental Setups}

\para{Training Datasets and LCMs.}
We used DeepCoder-Preview-Dataset~\citep{deepcoder2025} as our RL training datasets. 
We use the unit tests provided with the original datasets in our experiments.
We evaluate our method on three models: Qwen3-1.7B, Qwen3-4B \citep{yang2025qwen3} and Llama-3.2-3B-Instruct \citep{meta2024llama3.2}. 

\para{Evaluation Benchmarks.}
Following the evaluation setup of prior work \citep{wang2025angles}, we evaluated our method on the following three benchmarks: HumanEval Plus \citep{liu2023evalplus}, LiveCodeBench \citep{jain2024livecodebench}, and a subset of CodeForces \citep{Mirzayanov2015Codeforce} problems from DeepCoder-Preview-Dataset \citep{deepcoder2025}. 
Additional details can be found in Appendix~\ref{apdx:training_config}.


\para{Baseline Methods. }
To the best of our knowledge, prior work has not explored adaptive curriculum learning at the unit-test level. 
We therefore compare our method against problem-level curriculum and sample selection methods, which serve as the closest existing baselines to our setting. 
We additionally compare against RL algorithms designed to improve training efficiency. 
Additional details on the baseline methods can be found in Appendix~\ref{apdx:baseline}.

\subsection{Main Results}

\begin{table*}[t]
\centering
\small
\caption{Main results on Qwen3-4B at training step 60. 
We compare our method with vanilla GRPO and prior RL-based fine-tuning methods
on LiveCodeBench v5 (LCB), CodeForces, and HumanEval+.
``+ Ours'' denotes applying our method on top of the corresponding baseline.}
\label{tab:qwen3_4b_main}

\renewcommand{\arraystretch}{1.1}
\setlength{\tabcolsep}{8pt}
\newcommand{\plusours}{\quad + \textbf{Ours}}

\begin{tabular}{@{}l cc cc c c@{}}
\toprule
\multirow{2}{*}{\textbf{Method}}
  & \multicolumn{2}{c}{\textbf{LCB v5}}
  & \multicolumn{2}{c}{\textbf{CodeForces}}
  & \textbf{HumanEval+}
  & \multirow{2}{*}{\textbf{Avg.}} \\
\cmidrule(lr){2-3} \cmidrule(lr){4-5}
  & pass@1 & pass@8 & pass@1 & pass@8 & pass@1 & \\
\midrule
Qwen3-4B (Base)   & 23.1 & 31.1 & 11.0 & 24.6 & 75.4 & 33.04 \\
\midrule
Vanilla GRPO      & 26.0 & 33.8 & 13.2 & 26.6 & 77.8 & 35.48 \\
\plusours         & 27.1 & 34.8 & 13.1 & 26.9 & 78.1 &  \textbf{36.00}\,\textcolor{red}{\scriptsize ($+$0.52)}  \\
AdaRFT            & 25.7 & 33.9 & 14.7 & 28.1 & 78.6 & 36.20 \\
\plusours         & 26.1 & 34.0 & 15.4 & 30.0 & 79.2 & \textbf{36.94}\,\textcolor{red}{\scriptsize ($+$0.74)}  \\
GAIN-RL           & 24.6 & 31.8 & 12.3 & 24.2 & 78.9 & 34.36 \\
\plusours         & 25.4 & 33.1 & 12.8 & 24.8 & 77.7 & \textbf{34.76}\,\textcolor{red}{\scriptsize ($+$0.40)}    \\
\bottomrule
\end{tabular}
\end{table*}

\begin{table*}[ht]
\centering
\small
\caption{Results across models. We compare our method with the original model, vanilla GRPO, and Random-$K$
on LiveCodeBench v5 (LCB), CodeForces, and HumanEval+
using Qwen3-1.7B, Qwen3-4B, and Llama-3.2-3B-Instruct.}
\label{tab:main_results_all}

\setlength{\tabcolsep}{8pt}
\newcommand{\grp}[1]{\multicolumn{7}{@{}l}{\textbf{\textit{#1}}} \\}

\begin{tabular}{@{}l cc cc c c@{}}
\toprule
\multirow{2}{*}{\textbf{Method}}
  & \multicolumn{2}{c}{\textbf{LCB v5}}
  & \multicolumn{2}{c}{\textbf{CodeForces}}
  & \textbf{HumanEval+}
  & \multirow{2}{*}{\textbf{Avg.}} \\
\cmidrule(lr){2-3} \cmidrule(lr){4-5}
  & pass@1 & pass@8 & pass@1 & pass@8 & pass@1 & \\
\midrule

\grp{Qwen3-1.7B}
Original          & 13.2 & 22.2 & 4.6 & 12.8 & 62.6 & 23.08 \\
Vanilla GRPO      & 15.7 & 22.5 & 5.4 & 13.4 & 64.3 & 24.26    \\
Random-$K$        & 15.9 & 22.2 & 5.2 & 12.6 & 64.4 & 24.06    \\
\cmidrule(lr){1-7}
\textbf{Ours}     & 15.5 & 23.1 & 5.4 & 13.5 & 64.4 & \textbf{24.38}    \\
\midrule

\grp{Qwen3-4B}
Original          & 23.1 & 31.1 & 11.0 & 24.6 & 75.4 & 33.04 \\
Vanilla GRPO      & 26.0 & 33.8 & 13.2 & 26.6 & 77.8 & 35.48 \\
Random-$K$        & 25.7 & 35.2 & 13.0 & 25.4 & 77.9 & 35.44 \\
\cmidrule(lr){1-7}
\textbf{Ours}     & 27.1 & 34.8 & 13.1 & 26.9 & 78.1 & \textbf{36.00} \\
\midrule

\grp{Llama-3.2-3B-Instruct}
Original          & 6.2 & 13.8 & 1.5 & 4.8 & 45.5 & 14.36 \\
Vanilla GRPO      & 7.6 & 12.5 & 1.5 & 3.8 & 50.1 & 15.10    \\
Random-$K$        & 7.8 & 13.1 & 1.8 & 4.2 & 49.5 & 15.28    \\
\cmidrule(lr){1-7}
\textbf{Ours}     & 7.9 & 12.6 & 2.0 & 5.2 & 50.6 & \textbf{15.66}    \\
\bottomrule
\end{tabular}
\end{table*}

\para{Overall Performance.}
Table~\ref{tab:qwen3_4b_main} compares the performance of \texttt{LUA} with existing RL and curriculum learning baselines on Qwen3-4B. 
Across the evaluated benchmarks, \texttt{LUA} consistently improves code generation performance over the baselines. 
The gains are observed both on in-distribution (LCB v5, CodeForces) and out-of-distribution (HumanEval+), indicating that the policy provides useful training signals. 
Furthermore, as demonstrated in Table~\ref{tab:main_results_all}, our model improves performance across different model families and parameter sizes. 

\para{Combining Problem- and Test-Level Curriculum.}
\texttt{LUA} is complementary to existing curriculum learning methods, as it operates at the unit-test level rather than selecting training problems. 
As demonstrated in Table~\ref{tab:qwen3_4b_main}, combining problem-level curriculum methods further improves downstream performance, demonstrating that test-level selection provides additional benefits. 

\para{Efficiency of Test Selection.}
At the same training step, the best fixed single test achieves an average score of 36.32, 
while combining AdaRFT with \texttt{LUA} achieves 36.94. 
This demonstrates that the improvement does not come from reducing the number of executed tests, but from selecting informative tests during training.

\begin{table*}[h]
\centering
\small
\setlength{\tabcolsep}{3pt}
\caption{Results on the effect of unit test augmentation at training step 40 with Qwen3-4B. We use the same experimental setup and refresh the candidate set by sampling from the larger unit test pool every five training steps. }
\label{tab:augmentation}

\setlength{\tabcolsep}{4pt}

\begin{tabular}{lcc cc cc c c}
\toprule
& \multicolumn{2}{c}{Training}
& \multicolumn{2}{c}{\textbf{LCB v5}}
& \multicolumn{2}{c}{\textbf{CodeForces}}
& \textbf{HumanEval+}
& \textbf{Avg.} \\
\cmidrule(lr){2-3}
\cmidrule(lr){4-5}
\cmidrule(lr){6-7}
\cmidrule(lr){8-8}
\cmidrule(lr){9-9}

\textbf{Method}
& Aug.
& Selection
& pass@1
& pass@8
& pass@1
& pass@8
& pass@1
&  \\
\midrule

Original
& --
& --
& 23.1 & 31.1
& 11.0 & 24.6
& 75.4
& 33.04 \\

Fixed-Test RL
& \xmark
& Fixed 
& 25.4 & 35.5
& 14.2 & 28.4
& 77.8
& 36.26 \\

\texttt{LUA} w/o Aug.
& \xmark
& Adaptive
& 26.8 & 36.3
& 14.1 & 28.5
& 78.4
& 36.88 \\

\texttt{LUA} w/o Adpt. 
& \cmark
& Uniform
& 27.1 & 35.5
& 14.9 & 30.0
& 77.6
& 37.02 \\

\texttt{LUA}
& \cmark
& Adaptive
& 26.8 & 37.1
& 14.9 & 29.9
& 77.7
& \textbf{37.28} \\

\bottomrule
\end{tabular}
\end{table*}

\para{Effect of Unit Test Augmentation.}
Table~\ref{tab:augmentation} shows a consistent improvement as each component of \texttt{LUA} is introduced. 
Test augmentation provides an additional gain by training the model with a broader range of correct execution behaviors and execution feedback. 
Even with uniform sampling, the augmented test pool improves performance, suggesting that the expanded test suite itself provides useful training signals. 
Combining test augmentation with adaptive selection achieves the best performance, indicating that the two components are complementary. 
Furthermore, these results are obtained after 40 training steps, yet \texttt{LUA} outperforms the corresponding 60-step results in Table~\ref{tab:qwen3_4b_main}.

\subsection{How Does \texttt{LUA} Change?}

\begin{figure*}[ht]
\begin{center}

\subfigure[Pass rate]{
\label{fig:training_progress_pass}
\includegraphics[width=.45\linewidth]{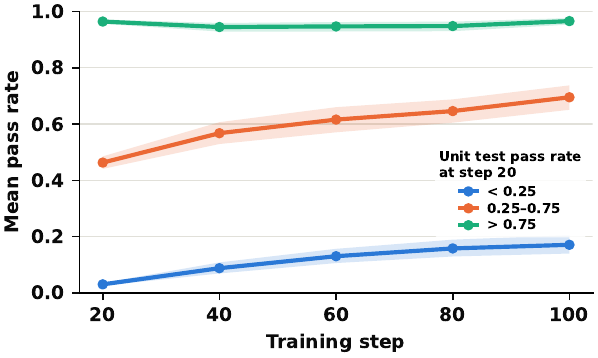}
}
\hfill
\subfigure[Selection weight relative to uniform selection]{
\label{fig:training_progress_weight}
\includegraphics[width=.45\linewidth]{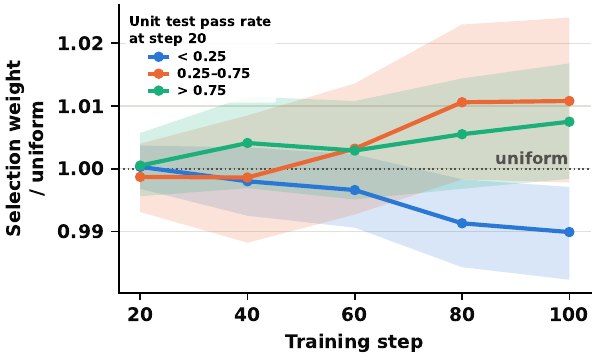}
}

\caption{
Candidate tests grouped by their unit test pass rate at Step~20 and tracked throughout training.
We randomly sampled 512 problems from the training set and the shaded regions indicate 95\% confidence intervals over problems.
}
\label{fig:training_progress}

\end{center}
\end{figure*}

We examine how the test selection of \texttt{LUA} changes during training. 
Figure~\ref{fig:training_progress} groups unit tests according to their pass rate at Step~20 and tracks both their pass rates and relative selection weights throughout training. 
The relative selection weight measures how likely each unit test is to be selected compared with uniform sampling, where a value of 1 corresponds to uniform selection. 
As the policy improves, the pass rate increases for unit tests that were initially hard or uncertain. 
Meanwhile, the selection weights of initially hard tests decrease, whereas those of initially uncertain tests increase.

%% file: conc.tex
\section{Conclusion} \label{sec:conc}

In this paper, we presented \emph{Large-Scale Unit Test Aligner }(LUA), a functional alignment framework for large code models that effectively leverages large-scale unit tests. 
LUA dynamically identifies uncertain unit tests and focuses on them, allowing the model to focus on functional behaviors that remain difficult to pass.  
Together, our test-selection policy and adaptive decoding strategy enable effective learning from large unit-test pools and can be naturally integrated with problem-level curriculum. 
Empirical results show that our method scales to large unit tests and improves code generation performance over existing methods. 

\para{Limitations. }The effectiveness of our algorithm depends on the quality of underlying models and the dataset. 
If the problem and tests are either too easy or too difficult for the model, the algorithm may not work well. 
Furthermore, our work is limited to setups where verifiable rewards are available and additional computational resources can be allocated for unit test generation. 

%% file: ai.tex
\subsection*{AI use statement}

In this work, we used generative AI tools to assist with writing refinement and code implementation.
We have not used generative AI tools for other tasks with required disclosure,
and the rest of the required disclosure tasks are not applicable to this work.
We have reviewed all AI-assisted work. 
LLM-generated code was verified and tested for correctness, and AI-assisted writing was reviewed by two authors.
We take responsibility for the final content of this work, including text, claims or artifacts produced with the aid of generative AI.

%% file: apdx.tex
\appendix

\section{Training Configuration}\label{apdx:training_config}

\paragraph{Training Configuration.}
The following table demonstrates the configuration used for training. We conducted experiments on four B200 GPUs. 
\begin{table}[h]
    \centering
    \caption{Training configuration}
    \label{tab:my_label}
    \begin{tabular}{cc}
        \toprule
        \textbf{Metric} & \textbf{Value} \\
        \midrule
        Number of GPUs &   4 \\
        Training batch size &   1024 \\
        Maximum prompt length &   8192 \\
        Maximum response length &  4096 \\
        Learning rate &   1e-6 \\
        KL loss coefficient &   0.001 \\
        Entropy coefficient &   0.001 \\
        Rollout constant &   8 \\
        KL coefficient &   0.00 \\
        Rollout tensor model parallel size &   1 \\
        PPO max token len per GPU & 500,000 \\
        \bottomrule
    \end{tabular}
\end{table}

\para{Implementation and Hyperparameter Details.}
We adopt GRPO \citep{deepseekai2025deepseekr1incentivizingreasoningcapability} as our policy optimization algorithm, implemented with VERL framework \citep{sheng2025verl}.  
For all experiments, we used a batch size of 1,024 for all experiments, with a group size of 8 and learning rate of $10^{-6}$ and $\sigma$ set to 0.1.

\section{Baseline}\label{apdx:baseline}

We compare \texttt{LUA} against the following baseline methods.
\begin{itemize}[leftmargin=*]
    \item \textbf{Vanilla GRPO} \citep{deepseekai2025deepseekr1incentivizingreasoningcapability}: Vanilla GRPO serves as the standard RL baseline without curriculum learning or selection.
    \item \textbf{AdaRFT} \citep{shi2025efficientreinforcementfinetuningadaptive}: AdaRFT adaptively adjusts the sampling of problems using external difficulty labels, providing a problem-level curriculum baseline. 
    \item \textbf{GainRL} \citep{wang2025angles}: GainRL selects the training problem using the model's internal signal, providing a problem-level curriculum baseline.
    \item \textbf{Random-$K$}: Random-$K$ randomly selects $K$ unit tests from the available test pool for each problem, serving as a unit-test level random selection baseline. 
\end{itemize}

\section{Policy Implementation}\label{apdx:policy_impl}

Each policy is implemented as an auxiliary linear head attached to the last layer of a base LCM.
Specifically, $\pi_\text{code}$ and $\pi_\text{unit}^\text{small}$ share a common backbone while each maintains its own lightweight head. 
This design introduces minimal additional parameters on top of the base model and ensures that all policies operate on a consistent embedding space. 
Moreover, all policies can be jointly optimized with a single reward signal, eliminating the need for policy-specific reward designs.

\section{LLM Usage}\label{apdx:llm}
LLMs were used to assist with code implementation and writing refinement.